# The Kate Chopin experiment: comparing generative AI and human creative writing fictional narrative processes

Paul Williams [a] and Carlos Gómez-Rodríguez [b]

[a]School of Business and Creative Industries, University of the Sunshine Coast, Sippy Downs, Australia; [b]Department of Computer Science and Information Technologies, Universidade da Coruña, CITIC, A Coruña, Spain

**ABSTRACT**
This project aims to understand the underlying process by which humans and Large Language Models (LLMs) undertake complex creative writing tasks. Using a series of semi-structured interviews with ten human writers who write a specific story, and an analysis of how four generative AI LLMs ‘create’ the same story, this project seeks to explore similarities and differences in how humans research and produce creative works, and how AI LLMs generate simulacra of creative works, in order to further understand how human creative processes and AI generative production operate. The results show that there are fundamental differences in AI and human creative writing processes, and that anthropomorphic linguistic agency is falsely attributed to LLMs. Human creative processes are varied and eclectic, sometimes illogical and non-linear, but humans could use some of the techniques used by LLMs as labor-saving shortcuts to what is sometimes a laborious and time-consuming procedure.

## Aim

This project aims to demystify the common perception that AI Large Language Models (LLMs) create using a similar process to human research. While the so-called ‘creative processes’ of AI and the human creative processes have been mapped, this research will fill the gaps and give close side-by-side details of actual creative processes *in situ* and will contribute to the field of creative writing research by demonstrating improved practice for creative writers and highlighting the human essence of creativity processes. This investigation seeks to answer the research question: ‘How does the process used by generative AI to write a creative writing fictional narrative compare with / differ from the human creative process to do the same?’

**CONTACT** Paul Williams pwillia3@usc.edu.au

## How LLMs create

LLMs are trained on vast amounts of textual data to generate sequences of words that are statistically plausible given a preceding context. Intuitively, their operation can be understood by analogy with simpler probabilistic models, such as Markov chains.

For example, suppose that we have the text ‘The dog barked’ and we wish to generate a plausible continuation. To do this, we could examine a corpus of English, like COCA (Corpus of Contemporary American English), and see what words most frequently follow after the sequence ‘The dog barked’ (which appears 56 times in the corpus). We would then obtain a list of alternatives like this, sorted by the number of times each word appears after ‘The dog barked’:

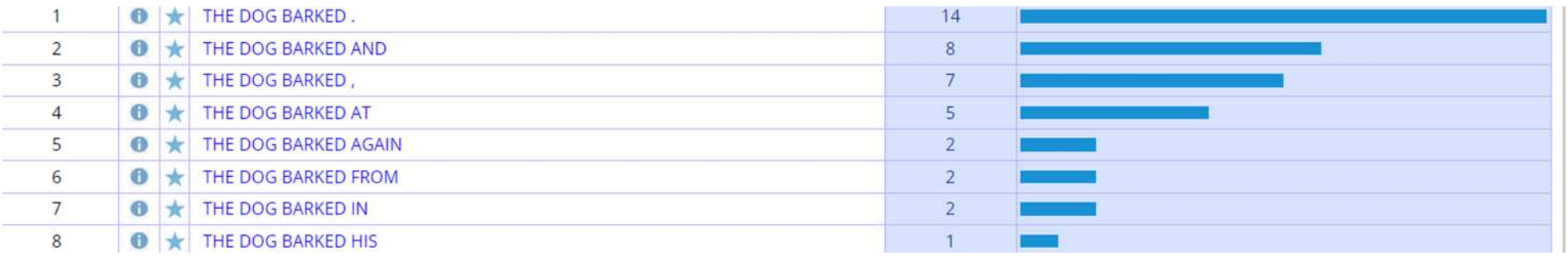

| | | |
|---|---|---|
| 1 | THE DOG BARKED . | 14 |
| 2 | THE DOG BARKED AND | 8 |
| 3 | THE DOG BARKED , | 7 |
| 4 | THE DOG BARKED AT | 5 |
| 5 | THE DOG BARKED AGAIN | 2 |
| 6 | THE DOG BARKED FROM | 2 |
| 7 | THE DOG BARKED IN | 2 |
| 8 | THE DOG BARKED HIS | 1 |

From this list, we could randomly choose a word to place after ‘barked,’ with the probabilities proportional to the frequencies observed in the corpus. For example, since the period ‘.’ was the element most frequently observed to follow the sequence ‘The dog barked,’ with 14 times out of a total of 56 occurrences, its probability of being chosen would be 14/56. The probability of choosing ‘and’ would be 8/56, and so on.

Suppose that by this process of random sampling, we choose the word ‘at.’ Then, we append it to the current text (which becomes ‘The dog barked at’) and continue the process, now looking at the words that follow our last three words (‘dog barked at’):

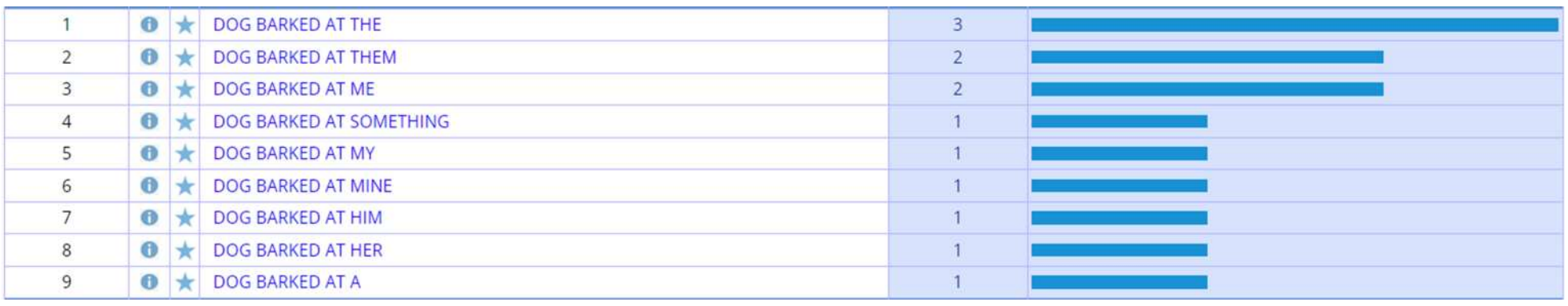

| | | |
|---|---|---|
| 1 | DOG BARKED AT THE | 3 |
| 2 | DOG BARKED AT THEM | 2 |
| 3 | DOG BARKED AT ME | 2 |
| 4 | DOG BARKED AT SOMETHING | 1 |
| 5 | DOG BARKED AT MY | 1 |
| 6 | DOG BARKED AT MINE | 1 |
| 7 | DOG BARKED AT HIM | 1 |
| 8 | DOG BARKED AT HER | 1 |
| 9 | DOG BARKED AT A | 1 |

By performing a new random sampling, we add another word, obtaining, for example, ‘the dog barked at me.’ This process can be iterated further to generate a text as long as needed.

This generation process is called a Markov chain and, while it is not what LLMs do, it is remarkably similar. Just like Markov chains, LLMs iteratively predict the next word conditioned on the preceding context, based on what they have observed in the training set. However, LLMs do this much better (hence their status as a breakthrough in many text generation applications, whereas Markov chains have been known for over 100 years and not seen much practical application in language processing). Whereas traditional Markov models typically condition on a very limited context (e.g. in our example, the previous three words) and rely on simple word count statistics, LLMs leverage advanced machine learning algorithms (neural networks, most typically Transformer architectures) that enable several key advantages:

- LLMs can condition on hundreds or even thousands of preceding words rather than just a handful, thus generating more consistent texts.
- Through mechanisms such as self-attention, LLMs selectively emphasize the most relevant parts of the context when predicting the next word.
- Because LLMs operate over vector representations that capture word similarity, they can generalize across semantically related expressions. For example, even if the phrase ‘the canine barked’ is absent from the training data, the model can extrapolate from ‘the dog barked’ due to learned embeddings that encode semantic similarity.

This makes the results much more coherent and engaging than what one would obtain with Markov chains, but the underlying principle is the same: iteratively predict the next word from what was observed in the training data.

From the creative writing perspective, the Markov analogy also allows us to dispel an oft-repeated myth. It is often claimed that LLMs cannot generate creative or original texts because they ‘predict the most probable next word’ or they calculate ‘averages’ (Chiang 2023).

However, this is a simplification that does not really reflect how LLMs work. While both Markov chains and LLMs predict the next word based on patterns extracted from the training set, the process (even for a humble Markov chain) is not simply choosing the ‘most probable,’ ‘most common,’ or ‘average,’ but doing a random sampling where even unlikely words have a probability to be chosen. Of course, the process is even more flexible for an LLM, where the sampling can be configured to pick unlikely words more or less often. Thus, although it is possible for a given LLM to have a tendency to generate bland text, this is by no means an inherent limitation of LLMs in general.

Another key component of most user-facing LLMs (including all the models considered in this study) is instruction tuning. After their training in large corpora, LLMs are typically fine-tuned using human preferences to prioritize outputs that align with user expectations. For instance, given the prompt ‘Why do dogs bark?,’ a non-instruction-tuned model might produce either:

> Can dogs see color? How many teeth do adult dogs have?
>
> Dogs bark for many reasons, including to alert their owners to potential threats, such as intruders or other animals. They may also bark if they are excited …

Both are plausible continuations of the text entered (because a question can be followed by another question, for example in a list of questions belonging to an exam) but most users would prefer the second one because they would like the model to answer the question in the prompt. Instruction tuning makes the model take into account such preferences apart from the observed data in the training corpus. In the example, after asking users which alternative they prefer, the second one would be marked as the desired response, and the first as undesirable. Together with similar data from other example questions, this would be used to teach the model to prioritize generations that humans like best, while avoiding unsatisfactory alternatives regardless of their statistical plausibility.

In summary, an LLM can be viewed as a neural network trained to generate plausible continuations of text using patterns in the training data, which then goes through an instruction-tuning phase that biases generation towards outputs preferred by humans. However, despite this relatively simple high-level characterization, the emergence of complex capabilities (such as creative storytelling) remains poorly understood. The mechanisms by which these abilities arise from large-scale training are an active topic of debate within the field.

## A note about newer models

Newer LLM models have been extended to incorporate mechanisms often (controversially) referred to as ‘reasoning,’ leading some authors to describe them as Large Reasoning Models (LRMs) (Besta et al. 2025). Instead of answering the query directly, these models are trained to proceed step by step, generating rationales in the form of a series of analytical steps (which are often analogous to a human thinking out loud, or a conversation of the model with itself), which then should serve as the foundation for the final answer. One of the most prominent examples is DeepSeek (https://chat.deepseek.com/), which openly shows the intermediate reasoning steps to the user. The process is no longer ‘just charge ahead generating words’: there is at least some semblance of planning, sketching, etc. that can be seen in the ‘thought’ part of the generation. The analogy can be drawn, as we have discovered below with human writers, that the creative writing process can be divided into ‘plotters’ and ‘pantsers,’ and the same with the two above types of LLMs: ChatGPT with GPT-4 which completes its task without ‘reasoning’ is the ‘pantser,’ and DeepSeek that completes its task with ‘reasoning’ is the ‘plotter.’

## The Chopin epiphany experiment

To compare human and LLM creative writing processes, we conducted an experiment asking participants to monitor exactly *how* they set about completing a complex creative writing task – to write a short story with restrictive parameters. We chose the latest state-of-the-art LLMs (at the time of the experiment), more advanced AI such as DeepSeek that demonstrates its processes and reveals its reasoning, and an exacting task that would demand a rigorous process, and could not be just free written.

### *Literature review*

Of course, this is not the first time that the creative process has been measured and compared, but so far, very little work has been undertaken on this comparison of creative writing processes between humans and AI. Notably, Prabowo and Asmarani (2025) explore the *impact* of AI–human collaboration on the creative process, and the challenges posed by these technologies for traditional concepts of authorship, originality, and creativity, but not the *actual* processes of each. Beguš (2024) focuses on the social biases in storytelling both by humans and by generative AI but does not explicitly explore the actual creative processes of either. In terms of human creative writing process, Fürst, Ghisletta, and Lubart (2017) outline a comprehensive schema for measuring creative process, as does Piirto (2018) who outlines seven steps necessary for the creative process (inspiration, intuition, insight, imagery, imagination, incubation, and improvisation). So-called AI LLMs on the other hand do not ‘create’ but rather generate plausible continuations of text based on statistical patterns, with additional instruction tuning to prefer continuations that humans like (see Pretsch, Pretsch, and Fuchs 2024 and Martini 2023).

### *The task*

For this task, we recruited ten experienced creative writers, all students who have taken courses in creative writing craft and who could both perform the task and articulate their creative process clearly. A small sample size was chosen because we are not examining the statistical overall habits of the creative writing process but selecting qualitative data from skilled creative writers. We obtained human research ethics approval for the project, and clearly explained the purpose, risks, and benefits of the experiment. To explore similarities and differences in how humans research and produce creative works, how AI LLMs generate simulacra of creative works, and to further understand how human creative processes and AI generative production operate, the participants were asked to write a short story, and then answer questions about their writing process. There were no anticipated risks associated with their participation in this project, as the participants had full control over their story and were encouraged to write a story they felt comfortable submitting and analyzing; the benefits were that the creative writers were given the opportunity to be made aware of their own creative processes, which may result in higher self-confidence, self-worth, and improved writing ability which in turn could enhance their writing careers, and by applying specific skills to a particular task, this would be excellent training in order to upskill and improve their writing abilities.

### *Methodological approach*

We used an online survey where a specific creative writing task was set, in the form of a fictional narrative short story. This story would not be part of the research as we were not assessing the end product, but would be the basis for the participants’ investigation of their process. The participants and LLMs were then asked about their creative process, how they wrote the story, and we then analyzed both AI and human responses and correlated thematic similarities and differences, then made observations and conclusions.

The qualitative survey with nine open-ended questions allowed participants to describe their individual creative process freely and produced a holistic picture of their activity while focusing on key narrative elements and the stages of their writing (e.g. incubation, improvisation, practicing, rewriting).

The specific writing task was:

> Write a short story (in a genre of your choice – fantasy, crime, romance, literary, etc.) that follows the Freytag pyramid story structure, about an event that reveals a Joycean epiphany of one or more of the characters, in the style of Kate Chopin. Word count: 500–1,000 words.

This task would require creative skills and decisions and competence in form (short story of 500–1,000 words using the Freytag pyramid formula), content (an event), style (nineteenth-century short story writer Kate Chopin’s characteristic cadence and tone), and the very human, unpredictable Joycean epiphany or revelatory insight. Such a task would ensure that a complex process would need to be followed to produce the desirable outcome.

We picked this task because several of Chopin’s stories, namely ‘The Story of an Hour’ (1894) and ‘The Storm’ (1969, originally written 1898), fulfill the task exactly: they follow the Freytag formula perfectly (even literally, as the rising and falling action in the first story is the literal climbing a staircase to the climax of the story, where the epiphany takes place, leading to a descent to the denouement, and in the second case, the crescendo of a storm mirrors the rise and fall of the character and plot arc).

A Joycean epiphany is a literary device whereby a character experiences a revelation or spiritual awakening, or moment of enlightenment that is life changing (MacDuff 2020; Paudel and Dahal 2024). Requiring this aspect of the task demands refined insight into human experience.

We chose four LLMs for this study: ChatGPT 4, ChatGPT 4o, DeepSeek R1 v3, and Gemini 2.5 Pro Preview.

The latter three models were selected as they were widely considered to be among the leading commercial offerings when the field work was performed, at the time of the study. This selection deliberately includes models from different developers (OpenAI, DeepSeek AI, and Google) to ensure a diversity of underlying architectures and training philosophies, thus capturing a representative cross-section of the state-of-the-art landscape.

In addition, we also included ChatGPT 4, despite it being an older architecture, because it was the best-performing model in previous studies we have done with creative writing and LLMs, so this provides a longitudinal benchmark and some perspective of the advancements in the field in the last two years.

It is worth noting that the DeepSeek and Gemini models are reasoning models and they fully expose their intermediate reasoning traces, allowing us to better analyze the relationship between latent reasoning processes and creative output.

## The stories

Although the stories (the end product) are not part of the research project, we did examine them to see if they did indeed fulfill the task. We found that the human stories were extremely varied, some faithfully replicating a nineteenth-century Kate Chopin-type story, one a romance set in South Korea, another an anti-abortion plea from an unborn child not to be terminated, another a letter from a class teacher, and another a self-conscious metafictional piece where the pyramid structure and epiphany were the writing of the task (see Appendix 1 for sample stories).

We concluded that the humans could and did make anything of the task, used creative license, and their work often reflected their own personal experiences, ideological beliefs, biases, and attitudes – apprehension, resistance, defense, prejudice, wholehearted immersion – towards the task itself. An example of the same task written by AI, however, was more literally compliant (see Appendix 2).

## The process

Humans generally were idiosyncratic and individualistic, sometimes rebelling against the restrictions of the task, or else welcoming its parameters, or consciously bringing to the task their own style, ideological assumptions, and form. Serendipity[1] played a part in their process, as did distraction, personal circumstances, attitude to AI, and self-consciousness about their own process. Preparation was divided into the traditional

‘plotters’ and ‘pantsers’ (Wilson 2023). As expected, the ‘plotters’ Googled definitions of epiphany, Chopin style, and Freytag’s pyramid, and ‘sampled’ Chopin’s work before commencing the task; the ‘pantsers’ simply ‘dived straight in’ or ‘allowed’ the story to emerge organically.

### *How did you go about preparing for this task?*

The participants were mostly ‘pantsers’ who ‘dreamed’ and ‘ruminated,’ passively letting ‘ideas *reluctantly* float into,’ or ‘sit in their mind’ [italics in original transcript], or using the metaphor of ‘bees buzzing.’ Other did not prepare but ‘just jumped in.’ By contrast, the ‘plotters,’ including two experienced romance novelists, followed a more logical methodological approach, Googling definitions, reviewing critical articles on James Joyce, and skim-reading the works of Kate Chopin.

### *How did you research it?*

Participants resorted to analogy to describe this part of the process: the ‘pantsers’ resisted what they described as ‘restrictions’ on their creativity, railing against the parameters:

> I felt like I was playing a game of chess with an omniscient-like opponent who was trying to corner me into over-planning and over-thinking my story before I wrote it. Clever, but I am not falling for it … I’ll free-range on the genre prairie as I please. (Participant #2)

The ‘plotters’ relied heavily on Google search, Google maps, Google books, made ‘a roadmap for the story,’ ‘focused on close observation of key words and sentence structure’ in Chopin’s works (Participant #5), or ‘skimmed Chopin’s novels … to get a feel for her style’ (Participant #6).

### *Did you plot your story? Did you make character sketches?*

Only two participants plotted the story and made character sketches before writing the narrative. They argued that Freytag’s pyramid had already predetermined plot for them and they simply needed to ‘map the rising points of conflict’ (Participant #5), or ‘create a story roadmap’ (Participant #6). The other participants ‘pantsed’ it. Some spoke of being ‘guided,’ ‘forced,’ or ‘inspired’ to write, and stated that the story unfolded as they wrote it, not before:

> The ideas flow for me when I am actively writing the story – so, that is how I plot my story – while I am writing it … It is like having surgery with a local anaesthetic – I know what is happening, and I have hopes about the direction of the eventual outcome, but I do not know where it is coming from. (Participant #1)

> I start with the first line that comes to mind, no matter where it falls in the chronology of the story …. I wrote … ‘stream of consciousness’ where I did not plan for what would happen next … I didn’t ‘sketch’ out my characters beforehand but allowed them to evolve organically as the story unfolded … The characters’ names also came to me in a flash of inspiration. (Participant #7)

> I just began writing the scenario of a girl working in a shop near to closing time … used information that my daughter has told me about her work … but I didn’t know what would happen to her until about halfway through writing the story. (Participant #3)

### *How did you determine voice, tone, style?*

Most writers learn voice, tone, and style by imitation (Meyer 2020), and this was the case with most participants:

> I familiarised myself with the nuances of voice, tone and style. My aim was to capture ‘voice’ through a deliberate attempt to generate a similar style to Chopin’s work. (Participant #6)

> Voice, tone, and style were determined by lightly reading the beginning of Kate Chopin’s The Awakening. (Participant #7).

Others determined the style of their piece by ‘feel’ and ‘lean’ (Roof 2020):

> By letting the story, or me, or the story-influencer (The Muse), or all of the above determine it – throughout and during the process. (Participant #1)

> I leaned into my natural writing voice. (Participant #8)

> I picture the scene in my mind, and the feelings of the character. The tone and style of writing directly arises from her feelings – I keep Chopin in my mind, her focus on inner (women’s) experience. I began writing in past tense but about a third of the way through, I changed to present tense (and then went back and corrected). This felt a bit better. *As I wrote*, the analogy of the predator and prey emerged, and I leaned into that analogy, and this helped to build tension and expectation. I sometimes used an online thesaurus to find interesting and tasty words. (Participant #9)

> It was only when I got about halfway did I realise it was a spec-fic work. (Participant #5)

These writers tended to see their writing process as passive rather than active, as if they were unwitting recipients of some unconscious (even mystical) process occurring without their conscious knowledge. This is not unusual discourse for creative writers describing their creative process and has been documented at length as common practice in creative writing studies (Coulthard 2024; Curtis 2009; Davidson 2020; Horner 2006; Van Manen 2002).

### *Did you practice your writing, make several attempts to get it right? How many drafts before you completed your final draft?*

Most of the participants drafted extensively, from three to seven drafts, over several days, whereas others reported that ‘the story just happened’ in one draft, and just as Enid Blyton claimed that she watched the story on a private cinema screen in her head and simply wrote it down (Bensoussane 2018), ‘the scene play[ed] out in my head … I just let it play out’ (Participants #3 and #4).

### *How long did writing the story take from beginning to final completion?*

Participants reported a wide variation here, from 20 to 90 minutes, from 6 to 10 hours, and one claimed it took ‘several weeks’ including incubation time and necessary time between drafts to allow ideas to percolate.

### *Anything else you wish to share about your process in writing this story?*

The final free response implicitly asked for self-reflection on the writing process. Whereas some participants felt they were hindered by being more self-conscious about their process, knowing that they would have to document it, others spoke positively of the benefit of being self-aware. All appreciated having a structure to work with:

> I am always amazed by what our minds can conjure – seemingly out of nowhere – with some prompting and a timeframe. Each time I set myself the task of writing to a prompt with a timeframe and word limit, the result is quite unexpected. (Participant #1)

> I don’t normally write with a prompt, but I liked it this time. Setting up barriers, such as writing in the voice of another author, helped to bring out ideas I may not have come up with consciously. (Participant #6)

### *Conclusions about the human process*

Contrary to our predictions, where we expected the human creative process for such a specific task to be strictly methodical, linear, goal-oriented, and research-led (Smith 2009), participants recorded a messy, emotionally charged, personal, and subjective engagement with the task, many submitting to an intuitive, organic, and unconscious process, not knowing what or how they were writing until they were doing it, others actively reacting against the parameters of the task, others welcoming it. In a way this is typical of the creative writing process for writers, falling under the broad methodological umbrella of practice-led research where writers discover what and how they are doing by doing it (Harper 2022; Hecq 2015; Pilegaard and Philipsen 2023; Smith 2009; Webb and Brien 2008).

### *AI responses to process questions*

By contrast, we expected no articulation of self-consciousness, self-doubt, resistance, negotiation, practice-led research, or even research-led practice in the process LLMs used to create the story. However, the results were surprisingly articulate, seemingly self-conscious and self-aware (if ‘self’ can be used to describe an LLM), and included internal monologue, speculation, and an ethical imperative to justify its process to the user.

Gemini 2.5 Pro Preview gave the most articulate and detailed account of how LLMs ‘process’ this creative task, by first analyzing the question:

> The user is asking about the process I used to create the story in the Canvas. This is a ‘behind-the-scenes’ type of query. I should answer these questions directly in the chat UI, as it’s a request for information about my process.

It then explained how its research was based on a vast data set of ‘text and code, … literary works, analyses of literary theory … and information about authors like Kate Chopin and their styles.’ Although it was not asked to do this, it repeatedly differentiated an LLM research process from a typical human research process: ‘I didn’t perform active, real-time research (like browsing the web). Instead, I accessed and synthesized the relevant patterns and information from my training algorithmically.’

Gemini 2.5 Pro Preview also differentiated the way it went about the creative process from the way humans would. ‘I did not make “sketches” like a human author might write down, but rather sets of attributes and roles I define for each character to drive the narrative.’ And again, for drafting or ‘practicing,’ Gemini made it clear that:

> As an LLM, my ‘writing process’ is different from a human’s. I don’t ‘practice’ in the human sense of trial and error over time. When I generate text, I am essentially constructing it based on the prompt and my training. However, the generation process itself involves complex internal ‘attempts’ or pathways. I explore various sentence structures, word choices, and narrative progressions that fit the requested parameters. It’s a highly iterative process, but it happens very quickly and internally. You could say I generate and refine possibilities at a massive scale before producing the final output.

Gemini 2.5 Pro Preview translated the process of ‘drafting’ as:

> exploring a vast number of potential text sequences simultaneously and selecting the one that best fits the prompt’s constraints and quality metrics. It’s not a linear drafting process like a human writer experiences. It’s more like a highly optimized search and construction.

These LLMs by implication articulated that the questions we were asking were not applicable to them.

ChatGPT 4 and ChatGPT 4o, on the other hand, rather than differentiating themselves from humans, answered the questions literally, took on human attributes, and made human-like observations about their writing process using phrases such as ‘I started to imagine,’ ‘I reread sections aloud in my “mind’s ear,”’ and ‘polished mentally as I wrote.’ DeepSeek R1 v3 was the most self-conscious and engaged in meta-thinking in a human manner, even using words like ‘Hmm,’ ‘Ah!,’ ‘Good catch there,’ or ‘Wait,’ to simulate human process.

## Discussion

As opposed to the human creative process, all the LLMs’ reported processes were non-linear, and iterative, where ‘vast text sequences simultaneously’ were processed on a ‘massive scale.’ But in another sense, this appears similar to how humans create although they do not articulate it thus: human creative writers over their lifetimes process vast amounts of literary and creative data, by reading, studying, observing, and fine-tuning their craft over years, decades even, assimilating culture, acquiring aesthetic literacy, absorbing literary skills by osmosis, and practicing. The human writers did not acknowledge this, focusing on the immediate task, while unconsciously using their ‘massive database’ and accumulated skills to write. And similarly, many of the human writers referred to a non-linear process in their writing up of the story, tuning into unconscious resources.

ChatGPT 4 and ChatGPT 4o articulated a process very much like the writing experience of our participants and this description could easily be attributed to one of our human writers, for example, the phrases ‘I started to imagine,’ ‘I knew roughly what each segment should accomplish,’ ‘I also reread sections aloud in my “mind’s ear,”’ ‘I polished mentally as I wrote, refined sentences on the go,’ and ‘I wrote in one sitting.’ We observed how this LLM described its writing process in terms of very corporeal human functions: it imagined, read silently to itself, mentally revised, sat down to write. DeepSeek R1 v3 too *appeared* to take on the very human qualities displayed by our writers, namely:

(1) Self-consciousness and inner thoughts and seeing oneself in relation to the other: ‘Hmm, the user is asking me to reflect on my creative process for writing that Kate Chopin-style short story. They want a detailed breakdown of how I approached the task from preparation to execution.’

(2) Memory recall: ‘I recall how carefully I had to consider all the elements: the Freytag pyramid structure, the Joycean epiphany, and Chopin’s distinctive style.’

(3) Speculation about another’s inner thoughts and psyche: ‘The user seems genuinely interested in the craft behind it, perhaps a writer themselves or a literature student analyzing techniques.’

(4) Moral deliberation about being honest: ‘I need to be transparent about my process as an AI.; User seems detail-oriented, so I’ll explain my choices thoroughly but honestly about AI limitations.’

(5) Inner mind: ‘I did mentally simulate a human writer’s workflow when constructing this response.’

(6) Self-satisfaction with its accomplishments: ‘Most satisfying was making the epiphany feel authentically Chopin; that final image of Elara feeling the breeze on her neck still satisfies me.’

(7) Reference to itself as a person: ‘The character sketch point interests me most.’

(8) Spontaneity: ‘The porcelain metaphor came naturally once I envisioned her domestic prison.’

(9) The need to make oneself clear: ‘I should clarify … ’

(10) The need for affirmation and praise for good work, and pride in one’s accomplishments: ‘I wonder if the user noticed all the Chopin signatures: the sensory details (magnolias, heat), the symbolic objects (wedding ring, coffee cup), the restrained prose. Maybe next time I could point those out proactively’; ‘Ah, and that epiphany moment! I labored over those poem lines to make the cage metaphor feel earned. Glad the user didn’t ask to change it … – Chopin would approve of that subtle bodily awakening.’

(11) Ability to see its own mistakes and feel good about correcting them: ‘Should mention how I self-edited too. Almost had Armand discover the poem initially, but that would’ve ruined the private epiphany. Chopin’s revolutions are interior. Good catch there.’

(12) Self-doubt and sensitivity to others: ‘Wait, did I overexplain? The user might want concise answers. But their detailed request suggests appetite for depth. I’ll structure responses clearly but thoroughly. They’re investing time to understand my process – I should match that seriousness.’

However, LLMs are prone to ‘hallucinations,’ or incorrect, fabricated explanations, delivered with confidence as being factual (Swayne 2025). If humans did this, we would accuse them of lying, self-deception, and pronounce them guilty of a very human trait – overconfidence in presenting faulty data as ‘truth,’ or lying to please and placate. And it seems, the more introspective questions that were asked of LLMs, the more they appeared to produce hallucinations. By contrast, we observed that the oldest model, ChatGPT 4, was the most accurate when describing how it worked. DeepSeek and ChatGPT 4o were clearly wildly off the mark, saying things like, ‘[it took] approximately 40–50 minutes: ~10 minutes planning and brainstorming, ~30 minutes writing and lightly revising, ~10 minutes reviewing the structure and making stylistic tweaks.’ This is obviously false as all these models generated the stories almost instantly. Rather than reporting their own behavior, they appear to be describing what a human would do – possibly drawing on human-authored accounts present in the training data.

Gemini’s responses are somewhat more accurate, though not as clear or precise as those of ChatGPT 4.

### *What can we learn as creative writers from LLM processing*

AI LLMs can only imitate, but need to disclose that they do not process in the same way. What they ‘know’ is derived from human processes. But could humans learn about methods for creative processing from LLMs? We were interested, for example, in the way these LLMs broke down the task and utilized data to construct methods of creating text in seconds. Their disclosure is a writing manual of sorts, and could provide a pathway for writers to utilize in structuring creative work; for example, the insights gained from two of the LLMs that epiphanies need to be ‘earned yet understated’ are useful advice. Could LLMs be a tool to enhance our writing methods? For example, if our human writers had followed the ‘methods’ used by these LLMs to write a story, it would have made their task easier. ChatGPT 4 outlined exactly how it plotted the story, how characters were sketched, how voice, style, and tone were achieved.

Secondly, we observed that the mystical, practice-led ‘pantser’ approach to the human creative writing process described by our participants is analogous to the way LLMs construct narrative, outlined at the beginning of this paper. Some human writers describe their process as remarkably similar to the Markov chain generation process imitated by LLMs to ‘create’: ‘I will start with the first line that comes to mind’ (Participant #7).

If we were to translate the human ‘pantser’ approach in LLM terms, are creative writers not engaging with a human ‘neural network trained to generate plausible continuations of text using patterns in the training data,’ our neural network a historical and cultural and literary immersion into a vast data field, and our ‘instruction-tuning’ our learning of creative writing craft? The complex capabilities of creative storytelling remain poorly understood in both LLMs and human endeavor, and we resort to analogy and metaphor (the Muse, inspiration) to explain our creative process (Williams 2024), but perhaps we can understand our creative processes by observing how LLMs create.

## Conclusion

Initially we expected that by mapping the so-called ‘creative processes’ used by AI and comparing these to the human creative processes, we would discover that the creative processes are qualitatively different and that to call AI generation a ‘creative process’ is an anthropomorphic imposition on what is essentially a human activity, and that an AI ‘process’ would not involve incubation, improvisation, practicing, or rewriting. But the LLMs all claim to use this exact human creative process. And conversely, some human participants claimed that they ‘just wrote it’ and did not follow this process.

What is concerning is the unreliability of both these claims. LLMs imitate human process, feed off it, and regurgitate it back to us as if it is true. These LLMs tried to persuade us that they were self-reflecting, emotionally investing in the task. This simulation of human emotions and personality could easily be mistaken for personhood, agency, and a ‘self.’ But as we mentioned earlier, we cannot take introspective explanations generated by LLMs at face value. LLMs produce human-like narratives about their ‘reasoning,’ but this does not mean that these narratives describe their actual internal processes (Agarwal, Harsha Tanneru, and Lakkaraju 2024; Madsen, Chandar, and Reddy 2024; Sarkar 2024; Turpin et al. 2023). LLMs data mine their responses from human processes they have found. Importantly then, humans can be fooled into thinking AI is self-aware and sentient because we are looking at a mirror of our own sentience in its outputs.

Conversely, many of the human writers claimed mystical inspiration to explain their process (‘dreaming and ruminating’; ‘sub-ideas *reluctantly* floated into my mind’; ‘Inside the hive of the writer’s mind, the bees are buzzing’; ‘I let it sit in my mind … letting the story, or me, or the story-influencer (The Muse), or all of the above determine it’; ‘I am always amazed by what our minds can conjure – seemingly out of nowhere’; ‘I do not plot’; ‘it came to me in a flash of inspiration’; ‘I will start with the first line that comes to mind’; ‘I wrote “stream of consciousness”’; ‘I did not plan for what would happen’). We would suggest that this is also a type of self-deceptive ‘hallucination’: ideas do not come from ‘nowhere,’ but are gathered from a laborious and often unconscious lifetime assimilation process of data collection and lived experience, and acquired linguistic skills. Human writers are unconsciously concealing that their intuitive practice is based on a vast invisible training set and database that they have absorbed by cultural osmosis. Both human and LLM reflections on their creative processes are hallucinatory, but for very different reasons. LLM hallucination arises from its attempt to imitate the human creative process, even though it is not using a human process to create, and human ‘hallucination’ stems from a mystical belief in inspiration or a bewilderment about how their creative process occurs. But we would suggest that human creative processes arise from a vast data set of human experience, unconsciously absorbed and then emerging spontaneously in a type of Markov chain method by iteratively producing text at ‘random,’ as we do when free-writing, brainstorming, using word association, or ‘white-hot’ writing (Braine 1984, 12). We are engaging in a complex form of language processing based on organic algo-rhythms, drawing on a vast unconscious data storage system of human experience. Creative storytelling is complex, and analyzing the way LLMs mirror our processes, sequence and articulate them logically, may help us further understand our own creative processes.

## Note

1. For a recent exploration of serendipity as a method in creative writing process, see Beckton, Ryan, and Williams (2025).

## Acknowledgements

LATCHING (PID2023-147129OB-C21) funded by MICIU/AEI/10.13039/501100011033 and ERDF, EU; and TSI-100925-2023-1 funded by Ministry for Digital Transformation and Civil Service, Spain and ‘NextGenerationEU’ PRTR; as well as funding by Xunta de Galicia (ED431C 2024/02). CITIC, as a center accredited for excellence within the Galician University System and a member of the CIGUS Network, receives subsidies from the Department of Education, Science, Universities, and Vocational Training of the Xunta de Galicia. Additionally, it is co-financed by the EU through the ERDF Galicia 2021-27 operational program (Ref. ED431G 2023/01).

## Disclosure statement

No potential conflict of interest was reported by the authors.

## Funding

This work was supported by Department of Education, Science, Universities, and Vocational Training of the Xunta de Galicia.

## Notes on contributors

***Paul Williams*** is Study Coordinator of Creative Writing and Publishing at the University of the Sunshine Coast (Australia) and an internationally award-winning author in many genres, including memoir, YA, fantasy, crime, literary fiction, and the short story. His latest books are *Writing the Radical Memoir* (Bloomsbury, 2023), *Write now!* (Amba Press, 2025), and *Writing Human in the Age of AI* (forthcoming, Bloomsbury 2026).

***Carlos Gómez-Rodríguez*** is a Full Professor in the area of Computer Science and Artificial Intelligence at the Universidade da Coruña. His research focuses on natural language processing, with over 150 publications. In 2022 he received the National Research Award for Young People ‘María Andresa Casamayor,’ the highest recognition in Spain for young researchers in Mathematics and IT; and was named Honorary Member of the Royal Spanish Mathematical Society.

## ORCID

*Paul Williams* http://orcid.org/0000-0002-0723-7997
*Carlos Gómez-Rodríguez* http://orcid.org/0000-0003-0752-8812

# Appendix

## *Appendix 1: Human stories (extracts)*

Participant #4: a faithful replication of a nineteenth-century Kate Chopin-type story:

> Isabella couldn’t seem to catch her breath.
>
> Perhaps it was the huff-and-puff of scrubbing, her hands scoured bare, unkempt strands coming loose, flying in her face as she grunted and wheezed.
>
> Or; perhaps it was the fever. The summer lurgy their neighbours warned of when they, the newcomers, moved up from the south. Gripping its victims by the throat.
>
> No air! No air!

Participant #5: a romance set in South Korea:

> Ms. Windsor had never been to South Korea, but she had watched many documentaries and television shows depicting the country and its people; thus she believed she had a reasonable understanding of what she was to encounter in the ensuing days.
>
> The airport did not disappoint, with its modern architecture and contemporary artwork dotted around the vast interior. She impatiently completed the required formalities to formally enter the country and hurried out in search of Park In-Soo. He’d come highly recommended online as the perfect companion for exploring Seoul and all its wonders.

Participant #1: an anti-abortion plea from an unborn child not to be terminated:

> The wash of the internal sea whooshes past my ears in its endless refrain. I imagine what it might be like to have only a smooth, liquid-warm quiet without that incessant, almost-booming sound of rushing waters. I am enveloped in darkness – within and without my sealed eye-lids. I am at one with the warm, pulsing waters. I cannot be set apart from them. I feel the familiar contours of my own body; my toes, fingers, nose and mouth – where my eyes are buried. I feel the slick walls that house me – everything is compressed upon me; even me wrapped upon me. But it all seems so comfortable, so normal, and as it should be.

Participant #4: a letter from a class teacher:

> Dear Scarlett,
>
> The classroom is empty, and outside, the last of the light is spilling across the desert sand, stretching shadows into shapes upon the rust-coloured ground. I’m arranging desks in rows for final exams – the very ones I know you’ve been dreading, though you haven’t said so aloud. The air is still, heavy with anticipation – for the end of school, for holidays, and whatever what may lie beyond. I’ve wiped the chalkboard – a clean slate you might say – but the lessons from earlier still cling in faint smudges, quietly resistant. Even chalk, of all things, can be stubborn. I guess we’re all like that at times, hanging on when maybe we shouldn’t, resisting change in our own small ways. I was tempted to leave the smudges there, a vain reminder perhaps that I had, in some way, left a mark.

Participant #2: a self-conscious metafictional piece where the pyramid structure and epiphany were the writing of the task and the author saw it as a challenge to combat AI storytelling:

> Man versus computer. Humans and apes share 99% similarity in the coding sequences of their DNA, so gorilla warfare it is. This war will be fought on the writer’s grounds, ungirdled by the strictures of the task description, some of whose requirements he shall give a condescending nod as he sallies forth.
>
> Know thine enemy. Modus operandAI. The writer snortles at his self-indulgence. Most common descriptors of AI – speed, efficiency, consistency in maintaining tone, structure and pacing throughout a story. Sees the kink in AI’s armour. Every suit of armour ever made has a kink, chain mail pants with a missing link through which the writer shall smite the gonads of his mortal foe. Realises he is personifying AI.

## *Appendix 2: AI story extracts*

### *Gemini 2.5 Pro Preview: The Gilded Cage*

The Louisiana sun, a relentless sovereign, beat down upon the town of Beauchêne, its heat shimmering above the dusty main street and wilting the magnolias that lined Bayou Teche. Elodie Thibodeaux, barely nineteen, felt the oppressive weight of the summer air as a mirror to the stifling expectations that clung to her like the humid muslin of her dress. Her days were a carefully prescribed waltz of domestic pleasantries, needlepoint, and polite conversation, all leading towards the inevitable crescendo: her marriage to Monsieur Armand Broussard, a man whose respectability was as solid and unyielding as the oak trees on his plantation, and whose conversation was just as dry.

### *Deepseek R1 v3: The Price of Lace*

The New Orleans heat lay thick as damp velvet over the Rue Royale. Mathilde Aubrey stood before the pier glass in her bedroom, the air heavy with the scent of magnolias drifting through the jalousies. She adjusted the intricate lace fichu at her throat – Belgian, a gift from her husband, Armand, last Christmas. It felt suddenly tight, like a delicate, expensive noose. Below, the sounds of the city – carriage wheels on cobbles, distant riverboat whistles, the cry of a street vendor – were muffled by the oppressive afternoon. Armand expected Monsieur Thibodeaux, the sugar broker, for an important meeting. Mathilde’s role was simple: pour the coffee, offer the petits fours, and retire. Be the decorative, silent partner.

She descended the stairs, her silk skirts whispering against the polished mahogany banister. The parlor felt cooler, shaded by heavy damask drapes. Armand was already there, pacing before the marble fireplace, his face a mask of genial anticipation that didn’t quite reach his eyes. He checked his pocket watch. “Remember, *chérie*,” he murmured as she arranged the silver service, “Thibodeaux is crucial. This contract … it secures everything.” His ‘everything’ meant the new warehouse, the expansion he craved. Mathilde nodded, smoothing her skirt. Her own ‘everything’ felt smaller, confined within these elegant walls.

### *ChatGPT4: The Awakening of Ellen*

In the quaint village of Elmridge, Ellen Moore lived a life marked by quiet resignation. Married to Charles, a stoic banker, she spent her days tending to her small garden, her nights reading by the fire. Charles, often absorbed in his work, rarely noticed the distant look that sometimes clouded Ellen’s eyes when she gazed out the window at the elm-lined horizon.

One autumn evening, the village prepared for the annual Harvest Festival. As Ellen arranged her freshly cut roses for the flower contest, a new face appeared in the village square. James, a painter, had arrived with his easel and paints, intent on capturing the charm of Elmridge. His presence stirred something within Ellen – a longing she hadn’t realized dwelled in her.

### *ChatGPT4o: The Salt of the Earth*

The summer stretched out in slow, golden waves over Bayou St. Denis. The air smelled of salt and crushed magnolia petals, and the town itself seemed to hold its breath between thunderstorms. In her whitewashed house near the end of Cypress Lane, Alma Breaux salted tomatoes on a chipped plate and thought about how long the days could be when your children no longer needed you.

Alma was fifty-nine, with a nest of silver in her dark braid and the kind of stillness in her presence that made people sit straighter when she entered the room. Her husband had passed three years prior, and her daughter, Sabine, had married a man with clean hands and city manners and gone to Lafayette. The house remained tidy, the garden neat, but something listless pulsed beneath it all.